\documentclass[a4paper,UKenglish,cleveref, autoref,thm-restate]{lipics-v2021}

\hideLIPIcs  

\usepackage{comment}
\usepackage[utf8]{inputenc}
\usepackage{amsmath}
\usepackage{amsthm}
\usepackage{booktabs}
\usepackage{algorithm}
\usepackage{tikz}
\usepackage{mathtools}
\usepackage{bm}
\usepackage{ascmac}
\usepackage{algpseudocodex}
\usepackage{xcolor}
\usepackage{xspace}
\usepackage{placeins}
\usepackage{float}

\newcommand{\HC}{\textsf{HC}}
\newcommand{\HP}{\textsf{HP}}
\newcommand{\PAUHC}{\textsf{PAU-HC}}
\newcommand{\Fin}{F_\mathrm{in}}
\newcommand{\Fex}{F_\mathrm{ex}}
\newcommand{\tw}{\operatorname{tw}}
\DeclareMathOperator{\trunc}{\tau}
\DeclareMathOperator{\cost}{cost}

\title{Pre-assignment Problem for a Unique Hamiltonian Cycle}
\titlerunning{Pre-assignment Problem for a Unique Hamiltonian Cycle} 
\author{Atsuki~Nagao}{Faculty of Core Research Natural Science Division, Ochanomizu University, Japan}{a-nagao@is.ocha.ac.jp}{https://orcid.org/0000-0002-1370-5240}{}
\author{Hirotaka~Ono}{Graduate School of Informatics, Nagoya University, Japan}{ono@nagoya-u.jp}{https://orcid.org/0000-0003-0845-3947}{}
\author{Kazuhisa~Seto}{Faculty of Information Science and Technology, Hokkaido University, Japan}{seto@ist.hokudai.ac.jp}{https://orcid.org/0000-0001-9043-7019}{}
\author{Karin~Umebayashi}{Graduate School of Humanities and Sciences, Ochanomizu University, Japan}{g2120507@is.ocha.ac.jp}{https://orcid.org/0009-0006-3786-7451}{}

\authorrunning{A.~Nagao et al.} %

\Copyright{Atsuki Nagao, Hirotaka Ono, Kazuhisa Seto, and Karin Umebayashi}

\ccsdesc[500]{Theory of computation $\rightarrow$ Computational complexity and cryptography $\rightarrow$ Problems, reductions and completeness; Theory of computation $\rightarrow$ Design and analysis of algorithms $\rightarrow$ Parameterized complexity and exact algorithms}

\keywords{Hamiltonian Cycle, unique solution, $\Sigma_2^P$-complete, treewidth, fixed-parameter algorithm} 

\category{} 

\relatedversion{} 

\nolinenumbers 

\EventEditors{}
\EventNoEds{0}
\EventLongTitle{}
\EventShortTitle{}
\EventAcronym{}
\EventYear{}
\EventDate{}
\EventLocation{}
\EventLogo{}
\SeriesVolume{}
\ArticleNo{}

\begin{document}

\hypersetup{pdfsubject={Preprint accepted to AAAI 2027}}

\maketitle
\begin{abstract}
The Hamiltonian Cycle problem is one of the most iconic problems in combinatorial search and computational complexity, central to both theoretical computer science and AI. 
While the Hamiltonian Cycle problem asks whether such a cycle exists, a deeper and long-studied question concerns when the solution is unique, a theme that has captured attention since the days of Hamilton's 19th-century Icosian Game.
In puzzles, planning, and human reasoning, uniqueness is often more desirable than mere existence.
In this paper, we initiate the algorithmic study of the Pre-assignment for Unique Hamiltonian Cycle problem (\PAUHC), which asks whether a graph can be made to admit exactly one Hamiltonian cycle by pre-assigning inclusion or exclusion constraints to a small number of edges. This problem refines classical notions of uniqueness by measuring how ``close'' a graph is to being uniquely Hamiltonian, capturing a quantitative analogue of a core idea in the Fewest Clues Problem (FCP) framework.

Our results expose the computational hardness of enforcing uniqueness: we prove that PAU-HC is $\Sigma_2^P$-complete in the Include, Exclude, and Mixed models, even on cubic planar bipartite graphs and split graphs, and hence on chordal graphs. 
We complement these hardness results by developing a problem-specific fixed-parameter algorithm for all three models, parameterized by treewidth.
The main difficulty is that optimizing pre-assignments separately for individual dynamic-programming states loses the correlations among partial solutions that survive under the same pre-assignment. We preserve these correlations across all structural states, obtaining a $2^{2^{O(\tw\log\tw)}}\cdot n$-time algorithm. 
More broadly, our results link structural graph theory with
reasoning under partial information, clarifying the complexity
of minimal guidance in puzzles, optimization, and search.
\end{abstract}

\section{Introduction}

The Hamiltonian Cycle Problem, a specialization of the Traveling Salesman Problem, is one of the most well-known NP-hard problems, even among non-experts. A \emph{Hamiltonian cycle} (resp., \emph{path}) in a graph $G=(V,E)$ is a simple cycle (resp., path) that visits every vertex in $V$ exactly once, and the Hamiltonian Cycle Problem (\HC) (resp.,  Hamiltonian Path Problem (\HP)) is the problem of determining whether a given graph contains a Hamiltonian cycle (resp., a Hamiltonian path). 

The Hamiltonian Cycle (or Path) Problem is fundamental and widely encountered in the fields of Artificial Intelligence (AI), Operations Research (OR), and Computer Science. For example, the Hamiltonian Path Problem was famously used in Leonard Adleman's pioneering demonstration of DNA computing~\cite{Adleman1994}. In AI, {\HC} and {\HP} frequently serve as benchmark instances for evaluating metaheuristics and solvers, due to their representative computational hardness~\cite{Kabir2024,Bekker2018,Lecoutre2015,Brockhoff2016}. Furthermore, because of their intrinsic routing and scheduling characteristics, many generalized problems, or problems that do not overtly exhibit such features, can often be formulated as Hamiltonian cycle/path problems, or alternatively, be reduced to them~\cite{Plaut2016Barter}. In this way, the Hamiltonian cycle/path problems play a critical role both as targets for AI applications and as theoretical foundations within the field.
In this paper, we explore the computational complexity of a new problem concerning the \emph{uniqueness} of Hamiltonian cycles/paths, that is, assigning constraints to achieve a unique Hamiltonian cycle/path.

Fundamentally, the term ``Hamiltonian cycle'' originates from a prominent mathematician, William Rowan Hamilton, who invented the 19th-century puzzle called the \emph{Icosian Game}. The Icosian Game involves finding a Hamiltonian cycle on the dodecahedral graph, which is \emph{cubic}; the degree of every vertex is 3. However, Hamilton's Icosian Game was said to have failed to gain popularity because it was too easy~\cite{Graves1889}. Indeed, the dodecahedral graph contains 30 Hamiltonian cycles, and one can be found with relative ease through simple trial and error. Therefore, graphs like the dodecahedral graph, which possess many Hamiltonian cycles, may not be ideal examples for the Icosian Game. Considering the nature of puzzles, a more suitable instance might be a graph with exactly one Hamiltonian cycle, a so-called \emph{uniquely Hamiltonian graph}. This perspective and the broader interest in graph theory have led many researchers to study Hamiltonian cycles and their uniqueness.

On the other hand, the uniqueness of a solution is paid considerable attention in a different context. 
In Combinatorial Optimization, the uniqueness of an (optimal) solution is one of the critical factors in computational complexity theory. The notion of a \emph{unique solution} has been noted to relate to the inherent difficulty in solving the satisfiability problem (SAT), and the current theoretically fastest SAT algorithm, PPSZ, is based on solving uniquely satisfiable $k$-SAT instances. On the other hand, problems that involve determining whether a unique solution exists (e.g., Unique SAT) are known to belong to higher complexity classes than NP and coNP, but still contained within $\Sigma_2^P$. The relationship with other intermediate classes, however, remains unclear. 
An exception is the Traveling Salesman Problem (TSP), where Unique TSP is shown to be $\Delta^P_2$-complete~\cite{Papadimitriou84}.

Returning to the Hamiltonian cycle, we can find many studies on the number of Hamiltonian cycles of a graph. 
The existence of sparse, low-degree, regular, uniquely Hamiltonian graphs is conjectured to be unlikely, as discussed in the section on related work. Intuitively, denser graphs are more likely to contain Hamiltonian cycles than sparser ones. From an algorithmic perspective, this leads to two key questions: determining the existence of a (unique) Hamiltonian cycle in a sparse graph, and, for graphs that do have a Hamiltonian cycle, estimating the extent to which the uniqueness property holds approximately. To clarify the concept of ``measuring how well the uniqueness property is approximately satisfied,'' one might draw an analogy to how Max SAT measures the degree of satisfiability for SAT. It is already known that determining whether a given graph is uniquely Hamiltonian is US-complete. The natural question then arises: how should we measure the degree to which a graph is uniquely Hamiltonian?

A uniquely Hamiltonian graph has two distinct properties: it is Hamiltonian, and its Hamiltonian cycle is unique. The longest cycle problem can generalize the degree to which a graph is Hamiltonian. However, this work focuses on measuring the ``uniqueness'' property. To capture this, we introduce the concept of Pre-assignment. A ``pre-assignment'' refers to a form of reservation where we assume the ability to pre-select up to $k$ edges. The problem then determines whether a Hamiltonian cycle exists under this pre-assigned constraint. For uniquely Hamiltonian graphs, $k=0$, 
and no such $k$ exists for non-Hamiltonian graphs. Thus, the closer 
$k$ is to $0$, the closer the graph is to being uniquely Hamiltonian, providing an intuitive measure of uniqueness.

In this framework, deciding whether $k$ exists is NP-complete and whether $k=0$ is US-complete. From these results, under reasonable computational complexity assumptions, the problem of determining the value of $k$ is Para-NP-hard, or even Para-US-hard concerning $k$. However, this research's central question is whether more refined results can be obtained.

\subsection{Related work}
\subsubsection{Uniqueness of a Hamiltonian cycle / the number of Hamiltonian cycles}
 It is well-established that any Hamiltonian cubic graph contains two Hamiltonian cycles; in other words, there is no cubic graph with exactly one~\cite{tutte1946hamiltonian}. 
 Sheehan conjectures that every Hamiltonian $4$-regular graph has a second Hamiltonian cycle, or no $4$-regular uniquely Hamiltonian graph exists~\cite{sheehan1975multiplicity}. 
As pointed out by Thomassen~\cite{Thomassen98}, combined with the $2$-factor theorem, this would imply that every Hamiltonian $r$-regular graph ($r\ge 3$) has a second Hamiltonian cycle, or the cycles would be the only regular uniquely Hamiltonian graphs. This is true for odd $r$, because Thomassen shows that in graphs consisting only of vertices with odd degrees, every edge appears in an even number of Hamiltonian cycles. Later, it is shown to be also true for  $r\ge 23$~\cite{haxell2007independent}. For more references, see ~\cite{goedgebeur2020graphs}, which studies graphs with a few Hamiltonian cycles. 

\subsubsection{Pre-assignment for Uniquifying a solution / Fewest Clues Problem}
Demaine et al.~\cite{Demaine18} introduced the Fewest Clues Problem (FCP) for investigating the complexity of uniquifying a solution of Puzzles.
For a decision problem $\mathcal{A}$ in NP, FCP determines whether a clue of size at most $k$ that induces a unique solution of a given instance $I\in \mathcal{A}$. 
They proved the computational hardness of the FCP for puzzles and satisfiability problems (SAT).
For example, $\Sigma_2^p$-completeness of \textsc{FCP Sudoku, FCP Planar 3SAT} and NP-completeness of \textsc{FCP 2SAT} are shown.
The $\Sigma_2^p$-completeness of the FCP versions of Picross 3D~\cite{Kimura20}, Rome~\cite{Goergen22}, and Fill-a-Pix~\cite{Higuchi19} have been known.

Horiyama et al. ~\cite{Horiyama24} introduced the pre-assignment problem for uniquification (PAU) by extending the notion of FCP to the optimization problems.
PAU has three pre-assignment models: Include, Exclude, and Mixed.
In the Include (resp. Exclude) model, we pre-assign the elements to include in (resp. exclude from) the optimal solution, and the Mixed model combines these two models.
The paper~\cite{Horiyama24} showed that computing the minimum pre-assignment for uniquifying the minimum vertex covers (PAU-VC) is $\Sigma_2^p$-complete on general graphs and is NP-complete on bipartite graphs under all three models.
It also provided FPT algorithms parameterized by the size of the minimum vertex cover for general graphs and an exponential-time algorithm for trees under all three models.
However, it remained open whether PAU-VC on trees is NP-complete.
An et al.~\cite{an26} showed that PAU-VC under the Include
model is fixed-parameter tractable parameterized by
clique-width (and hence polynomial-time solvable on trees)
and admits linear-time algorithms on split graphs and
unit interval graphs.
More recently, Fioravantes et al.~\cite{fioravantes2026} studied a related problem of deleting vertices to obtain a graph with a unique minimum vertex cover.
Unlike in the Include model of PAU-VC, the deleted set need not be contained in a minimum vertex cover of the original graph.

\paragraph*{Treewidth, logic, and higher-level quantification.}
Courcelle-type meta-theorems for MSO$_2$ optimization
already imply that PAU-HC is fixed-parameter tractable
parameterized by treewidth
\cite{CourcelleMosbah1993,LokshtanovEtAl2026}.
Indeed, one can quantify edge sets encoding a pre-assignment
and a Hamiltonian cycle, and require that no distinct
Hamiltonian cycle is compatible with the same pre-assignment.
Thus, these meta-theorems establish fixed-parameter
tractability in principle, whereas our problem-specific
algorithm gives the explicit running time
$2^{2^{O(\tw\log\tw)}}\cdot n$.

Recent work has related quantifier alternation and projection
to towers of exponentials in the treewidth dependence.
ETH-tight double-exponential bounds are known for two-block
QBF, projected model counting, and Choosability
\cite{FichteHecherPfandler2020,FichteEtAl2023,
MarxMitsou2016}. However, transferring such a lower bound
requires a reduction that preserves or suitably compresses
treewidth. Indeed, polynomial-hierarchy completeness alone does not
imply double-exponential dependence
\cite{BliznetsHecher2024}. Consequently, these results do not
establish a lower bound for \PAUHC{}, but they provide relevant
context for the double-exponential dependence of our
survival-profile dynamic program.

\subsection{Our Contributions}

We introduce and study the \emph{Pre-assignment for Unique Hamiltonian Cycle} problem (\PAUHC), which asks whether the uniqueness of a Hamiltonian cycle can be enforced by pre-assigning a small number of edge constraints. This formulation connects classical ideas of uniqueness in combinatorics with the algorithmic viewpoint of the Fewest Clues Problem (FCP). Our contributions are summarized as follows:

\begin{itemize}
    \item \textbf{Hardness results under structural restrictions:} We prove that \PAUHC{} is $\Sigma_2^P$-complete even when restricted to structured graph classes, including cubic planar bipartite graphs and split graphs. These reductions require much more than the usual existence conditions used in NP-completeness proofs. 
    They must ensure that no unintended solutions exist, making the construction more intricate than standard reductions. Moreover, these gadgets must be embedded in a way that respects the structural constraints of the target graph class. This highlights that the complexity of \PAUHC{} on a graph class cannot be directly inferred from the complexity of HC on the same class.

\item \textbf{Fixed-parameter algorithms with respect to treewidth:} We design a $2^{2^{O(\tw\log\tw)}}\cdot n$-time algorithm for all three models of PAU-HC. Unlike HC, which asks only whether a Hamiltonian cycle exists, PAU-HC has an optimization aspect: it seeks a small set of pre-assigned edges that singles out a unique Hamiltonian cycle. In this respect, PAU-HC is algorithmically closer to TSP than to the mere existence problem HC. The central difficulty, however, is specific to uniquification: optimizing pre-assignments independently for individual dynamic-programming states loses the correlations among partial solutions that survive under the same pre-assignment. To overcome this difficulty, our algorithm represents the joint effect of a pre-assignment by a survival profile, which simultaneously records, for every structural state, whether zero, one, or at least two compatible partial solutions remain. This establishes fixed-parameter tractability with respect to treewidth for the Include, Exclude, and Mixed models.

\end{itemize}
Taken together, our results clarify the boundary between existence and uniqueness in Hamiltonian solutions. The hardness results demonstrate the computational cost of ruling out alternative Hamiltonian cycles, even under strong structural constraints. In contrast, the fixed-parameter result shows that bounded treewidth still makes uniquification tractable, although it requires substantially richer state information than Hamiltonian search alone.

\section{Preliminaries}

We begin by fixing the notation and terminology used throughout this paper. 
All graphs considered are finite, simple (i.e., without loops or multiple edges), and undirected.
A graph is denoted by $G = (V, E)$, where $V$ is the finite set of vertices and $E \subseteq \binom{V}{2}$ is the set of edges.
For a vertex subset $S \subseteq V$, we write $G[S]$ to denote the subgraph of $G$ induced by $S$. 
For two disjoint vertex subsets $A, B \subseteq V$, we denote by $E(A, B) \subseteq E$ the set of all edges with one endpoint in $A$ and the other in $B$.

A \emph{path} in $G$ is a sequence of distinct vertices $(v_{i_1}, v_{i_2}, \ldots, v_{i_k})$ such that $\{v_{i_j}, v_{i_j+1}\} \in E$ for all $1 \le j < k$.
A \emph{Hamiltonian cycle} in $G$ is a cycle that visits every vertex in $V$ exactly once. 
Formally, it is a sequence of distinct vertices $(v_{i_1}, v_{i_2}, \ldots, v_{i_n})$, where $n = |V|$, such that $\{v_{i_j}, v_{i_{j+1}}\} \in E$ for all $1 \le j < n$, and $\{v_{i_n}, v_{i_1}\} \in E$. 
We identify a Hamiltonian cycle with its edge set; thus,
sequences differing only by cyclic rotation or reversal
represent the same Hamiltonian cycle. 
Given a graph $G = (V, E)$, we denote by $\mathcal{H}(G)$ the set of all Hamiltonian cycles in $G$. 
Let $C \subseteq E$ be a subset of edges. We say that a Hamiltonian cycle $H \in \mathcal{H}(G)$ \emph{includes} $C$ if $C \subseteq H$. In this paper, we will be concerned with edge subsets $C \subseteq E$ that are required to be contained in a (unique) Hamiltonian cycle. We refer to such edge sets $C$ as \emph{pre-assigned edges}.

We introduce the FCP version of the Hamiltonian Cycle problem, which we refer to as \textsf{FCP Hamiltonian Cycle} or \PAUHC.
A \emph{pre-assignment} for a Hamiltonian Cycle $C$ is a pair of edge sets $(\Fin, \Fex)$, where $\Fin$ is the set of edges that must be included in $C$, and $\Fex$ is the set of edges that must be excluded from $C$.
A pre-assignment for a Hamiltonian Cycle $C$ is \emph{feasible} if there exists a unique Hamiltonian Cycle $C\subseteq E$ such that $\Fin\subseteq C$ and $\Fex\cap C = \emptyset$.
The size of the pre-assignment is defined as $|\Fin| + |\Fex|$.
\PAUHC\ has three pre-assignment models: Include~(i.e., $\Fex=\emptyset$), Exclude~(i.e., $\Fin=\emptyset$), and Mixed.
\begin{definition}[\PAUHC]
Given an undirected graph $G = (V, E)$ and an integer $k$, the \emph{Pre-Assignment for Unique Hamiltonian Cycle} problem (\PAUHC) asks whether there exists a pre-assignment $(\Fin, \Fex)$ of total size at most~$k$ that induces a unique Hamiltonian cycle satisfying the above constraints.  
The default \emph{Mixed} model allows both $\Fin$ and $\Fex$; restricted cases include the \emph{Include} model ($\Fex = \emptyset$) and the \emph{Exclude} model ($\Fin = \emptyset$).
\end{definition}

We note that, as in the case of pre-assignment for Vertex Cover~\cite{Horiyama24}, the Mixed model generalizes both the Include and Exclude models, and for complexity purposes, these three models often behave similarly.

\section{Hardness Results}
In this section, we show the $\Sigma_2^P$-hardness of \PAUHC\ on general graphs, cubic planar bipartite graphs, split graphs, and chordal graphs.
For all three models, membership in $\Sigma_2^P$ follows
by existentially choosing a pre-assignment of size at most
$k$ and a compatible Hamiltonian cycle, and universally
ruling out any other compatible Hamiltonian cycle.

\subsection{General Graphs and Cubic Planar Bipartite Graphs}
We introduce a polynomial-time reduction from \textsf{FCP 1-in-3SAT}~\cite{Demaine18}, using a similar idea to the reduction from \textsf{SAT} to \textsf{HC}~\cite{GareyandJohnson76}.
Here, \textsf{FCP 1-in-3SAT} asks, given a CNF formula $\phi(x)$ and an integer $k$, whether there exists a pre-assignment of size at most $k$ to $x$ such that $\phi(x)$ has a unique solution.
The reduction in~\cite{GareyandJohnson76} introduced vertex gadgets, clause gadgets, required-edge gadgets, and exclusive-OR gadgets. 
A required-edge gadget represents a vertex for which a specific connecting edge must be used in a Hamiltonian cycle, and exclusive-OR gadgets connect vertex gadgets and clause gadgets.
Since these gadgets have more than one Hamiltonian path for some assignments, the same reduction is not suitable for \PAUHC.
To avoid this issue, we modify the required-edge gadget as described below.

\begin{figure}[htb]
\begin{center}
 \includegraphics[width=80mm]{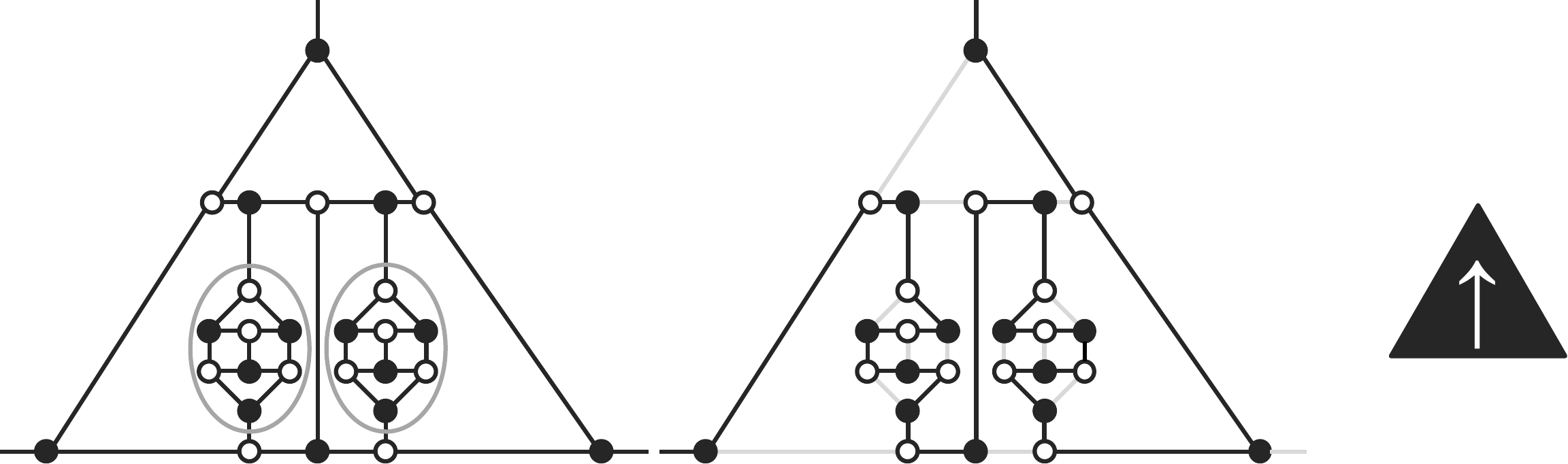}
 \caption{Left: required-edge gadget. Center: one possible Hamiltonian path on this gadget. Right: the symbol denoting this gadget.}
 \label{fig:requiregadget}
\end{center}
\end{figure}

Our reduction from the 3CNF formula $\phi(x)$ to a graph $G(V, E)$ introduces new gadgets.
Figure~\ref{fig:requiregadget} shows a required-edge gadget.
This gadget has three edges that connect to the outside of the gadget, and it admits a Hamiltonian path only either ``from left to up'' or ``from right to up.''
This gadget ensures that the upper edge must be included in any Hamiltonian cycle and can be viewed as a replacement for a vertex of degree three.
Note that, because this gadget requires the upper edge to be part of any Hamiltonian cycle, Hamiltonian paths within this gadget must not traverse directly from left to right.
We also observe that this gadget can have many Hamiltonian paths due to the diamond-shaped subgraph (the region enclosed by the gray circle), which allows multiple traversal configurations.
To enforce a unique Hamiltonian path through this gadget, one can confirm that four pre-assignments are necessary and sufficient for the include model.
Similarly, it can be verified that two pre-assignments are necessary and sufficient for both the exclude and mixed models.
For the remainder of this paper, we represent the required-edge gadget with a triangle labeled with an upward arrow ($\uparrow$), where the direction of the arrow indicates the required edge.
Since this gadget is a bipartite graph, we use different markings to distinguish types: if the outer vertices are black, we denote it as a white arrow on a black triangle; if the outer vertices are white, we denote it as a black arrow on a white triangle.

\begin{figure}[htb]
\begin{center}
 \includegraphics[width=80mm]{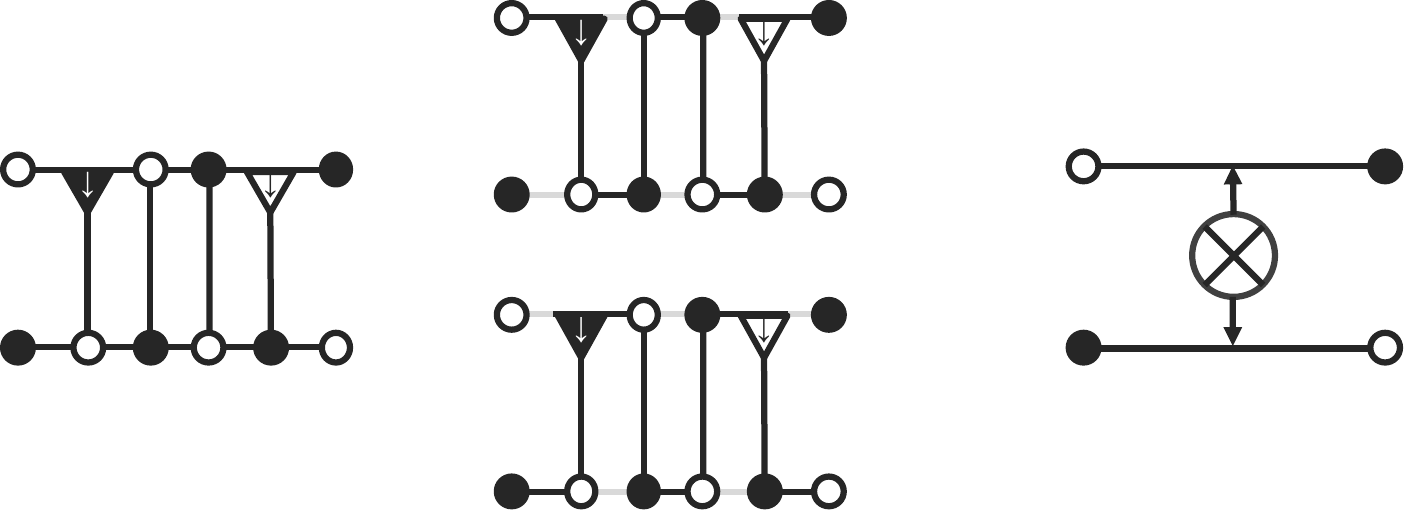}
 \caption{Left: exclusive-OR gadget and its symbol. Right: possible Hamiltonian paths and their symbols.}
 \label{fig:ORgadget}
\end{center}
\end{figure}

Using the required-edge gadget, we also introduce the exclusive-OR gadget, shown on the left side of Figure~\ref{fig:ORgadget}.
This gadget ensures that the terminal edge on either the top side or the bottom side can be included in the Hamiltonian path.
By interpreting the top side as one edge and the bottom side as another, the gadget guarantees that only one of them can be included in any Hamiltonian path.
This condition implies that the gadget functions as an exclusive-OR between the two edges.
We represent this gadget as shown on the right side of Figure~\ref{fig:ORgadget}.

\begin{figure}[htb]
\begin{center}
 \includegraphics[width=60mm]{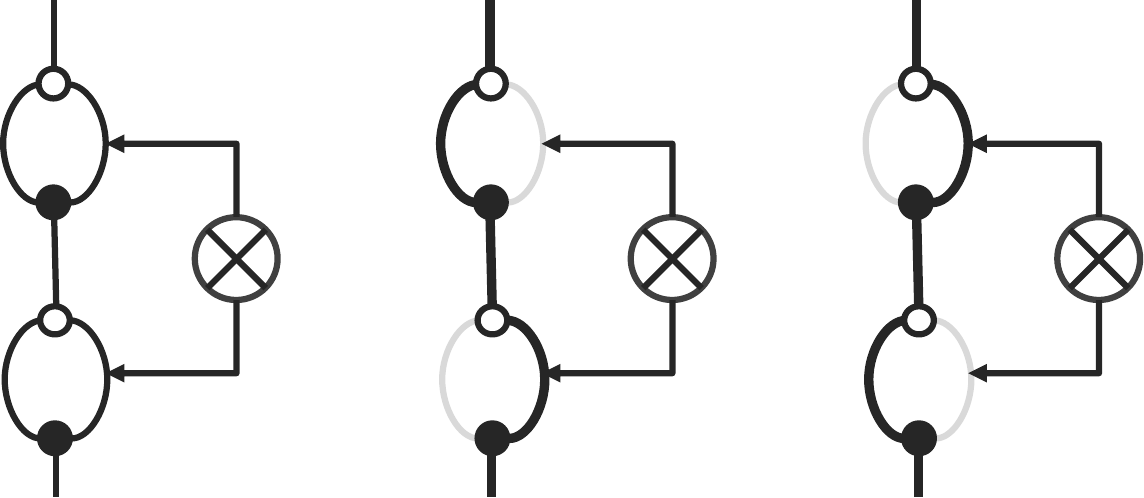}
 \caption{A variable gadget and its possible Hamiltonian paths}
 \label{fig:vertexgadget}
\end{center}
\end{figure}

The exclusive-OR gadgets allow us to construct a vertex gadget, as shown in Figure~\ref{fig:vertexgadget}.
This gadget and the exclusive-OR gadget are almost the same as the original gadgets in~\cite{GareyandJohnson76}, except that the required-edge gadget has been modified.
One can confirm that this vertex gadget admits two Hamiltonian paths: one path that includes $e_i$, and another that includes $\overline{e_i}$.
These two Hamiltonian paths represent the truth value of a variable:
a Hamiltonian path using $e_i$ corresponds to $x_i = 1$, while a path using $\overline{e_i}$ corresponds to $x_i = 0$.

\begin{figure}[htb]
\begin{center}
 \includegraphics[width=80mm]{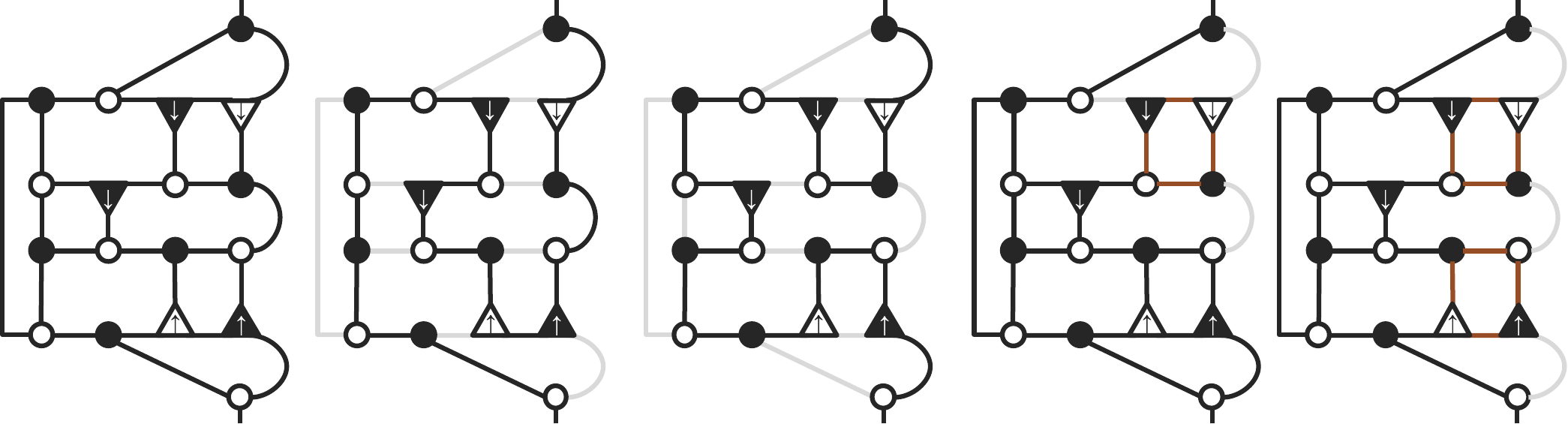}
 \caption{A clause gadget, its Hamiltonian paths, and contradictions}
 \label{fig:clausegadget}
\end{center}
\end{figure}

Since our proof presents a reduction from \textsf{FCP 1-in-3SAT}, our clause gadgets must satisfy the following condition: they should admit exactly one Hamiltonian path if and only if exactly one of the corresponding literals is assigned true, and no Hamiltonian path otherwise.
Figure~\ref{fig:clausegadget} shows a clause gadget, which includes three key edges, $e_{j,1}$, $e_{j,2}$, and $e_{j,3}$.
One can confirm that this gadget admits exactly three Hamiltonian paths, each of which omits exactly one of the edges in ${e_{j,1}, e_{j,2}, e_{j,3}}$.
Attempting to construct a Hamiltonian path that includes either all three of these edges or none of them leads to a clear contradiction.
The cases in which exactly one of them is included also lead to contradictions, as illustrated in the second graph from the right in Figure~\ref{fig:clausegadget}.
Therefore, this clause gadget correctly enforces the 1-in-3 constraint.

To represent the relation that clause $c_j$ contains the literal $x_i$ or $\overline{x_i}$, we use an exclusive-OR gadget.
We replace the top side of the exclusive-OR gadget with either $e_i$ or $\overline{e_i}$ from a vertex gadget, and the bottom side with one of $e_{j,1}$, $e_{j,2}$, or $e_{j,3}$ from a clause gadget.
The exclusive-OR gadget then guarantees the correct consistency between the vertex and the clause.
For example, when an exclusive-OR gadget connects $e_i$ and $e_{j,1}$, one can confirm that if a Hamiltonian path on the vertex gadget includes $e_i$, then the Hamiltonian path on the clause gadget must not include $e_{j,1}$.

\begin{figure}[htb]
\begin{center}
 \includegraphics[width=80mm]{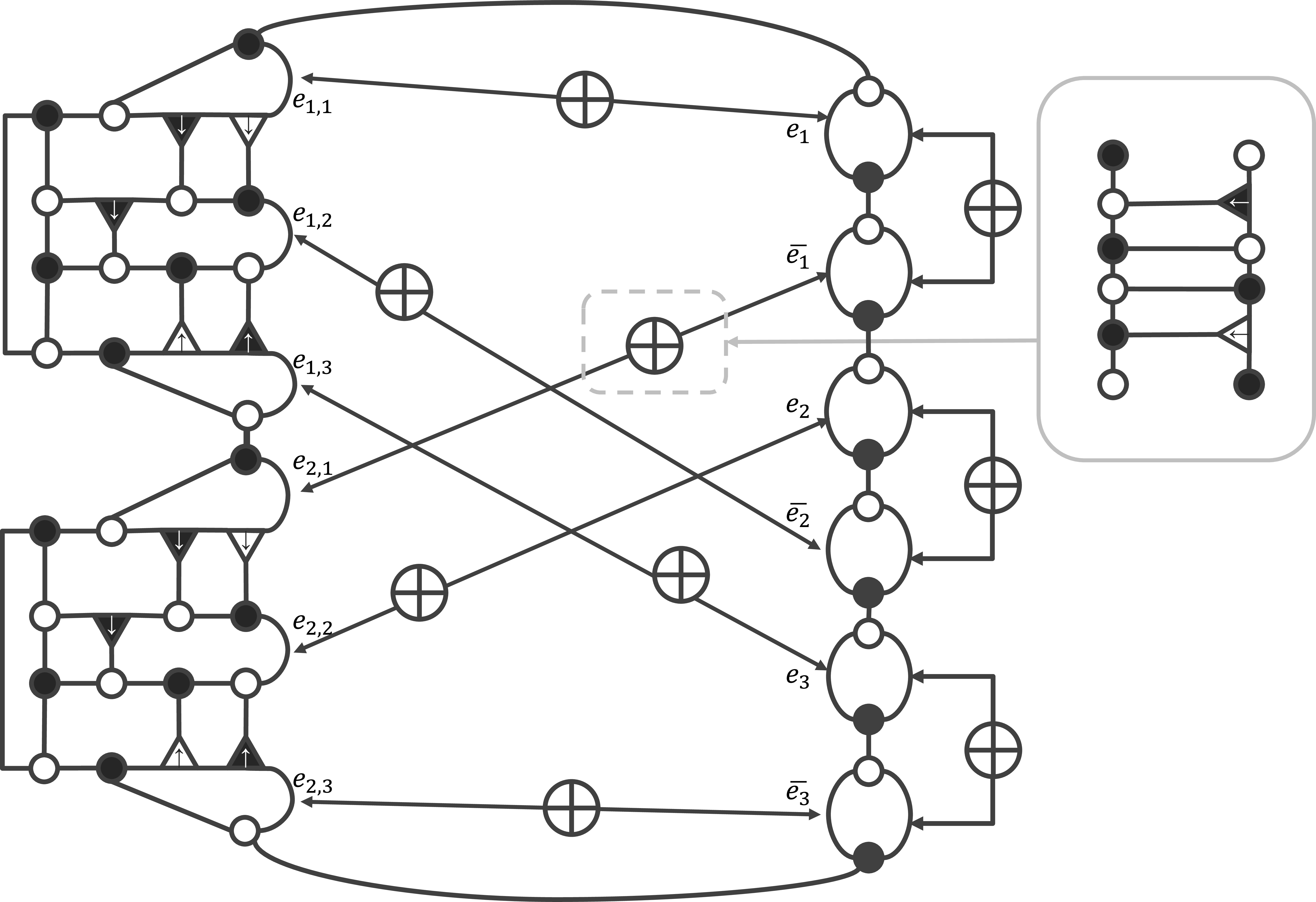}
 \caption{A reduced graph from $\phi=(x_1\lor \overline{x_2}\lor x_3)\land(\overline{x_1}\lor x_2\lor \overline{x_3})$ }
 \label{fig:reducedgraph}
\end{center}
\end{figure}

For each literal appearing in each clause of $\phi(x)$, we connect the corresponding vertex gadget and clause gadget using the exclusive-OR gadget as described above.
If a literal occurs multiple times, its first XOR gadget replaces $e_i$ or $\overline{e_i}$, and each subsequent one replaces either outer top edge of the preceding gadget.
Both outer top edges encode the same terminal choice (Fig.~\ref{fig:ORgadget}), so all occurrences represent the same truth value.
Each edge is replaced at most once, and the resulting
graph remains cubic and bipartite.
Either outer top edge of the last gadget can also encode a variable pre-assignment.
By applying this construction throughout the formula, we obtain a graph $G(V,E)$ from $\phi(x)$, as illustrated in Figure~\ref{fig:reducedgraph}.

Thus, from an instance $(\phi,k)$ of FCP 1-in-3SAT, we obtain an instance $(G,k')$ of PAU-HC.
Here, $k'=k+4r$ in the Include model and $k'=k+2r$ in the Exclude and Mixed models, where $r$ is the number of required-edge gadgets in $G$.

For the reduction, we can prove its completeness and soundness by carefully checking the conditions, which leads to the theorem below. 

\begin{theorem} \label{thm:hardness}
 \PAUHC~is $\Sigma_2^P$-complete under include model, exclude model, and mixed model.
\end{theorem}

{\color{black}
\begin{proof}
\PAUHC~is clearly in $\Sigma_2^P$, as it can be solved by a nondeterministic algorithm that guesses a pre-assignment and verifies the uniqueness of the solution using an \textsf{NP} oracle.

To show $\Sigma_2^P$-hardness, we use the reduction from a 3CNF formula $\phi(x)$ and an integer $k$ to a graph $G(V,E)$, as constructed above.

Suppose that $(\phi(x), k)$ is yes-instance for \textsf{FCP 1-in-3 SAT}.
Then there exists a pre-assignment on $x$ such that $\phi(x)$ has exactly one satisfying assignment in the 1-in-3 sense.
For each pre-assigned variable $x_i$, we include an edge representing its assigned literal or exclude an edge representing the opposite literal, according to the model.
In addition to this, each required-edge gadget receives the pre-assignments as defined in its construction, depending on the model (include, exclude, or mixed).
Under these pre-assignments, exactly one compatible Hamiltonian cycle remains, corresponding to the unique satisfying assignment of $\phi(x)$.
Moreover, the consistency between gadgets is guaranteed by their construction.
Therefore, $(G(V,E), k')$ is a yes-instance for \PAUHC.

Now suppose that $(G(V,E),k')$ is a yes-instance for \PAUHC. 
This means there exists a pre-assignment on $k'$ edges such that the resulting graph admits a unique Hamiltonian cycle.

In each required-edge gadget, at least four pre-assignments in the Include model or two in the Exclude and Mixed models are necessary to fix its internal paths, independently of its terminal behavior.
Therefore, there are at most $k$ remaining pre-assigned edges outside of the diamond-shaped subgraphs in the required-edge gadgets.

We first consider the Include model.
Consider now a pre-assigned edge $e$ in a variable gadget representing $x_i$.
If $e$ appears in both of the two possible Hamiltonian paths on the gadget, then the pre-assignment provides no information about the variable.
If $e$ appears in only one of the two paths, then the pre-assignment enforces that path to be taken, thereby assigning a value to $x_i$.
Next, consider a pre-assigned edge $e$ in a clause gadget.
Recall that each clause gadget admits exactly three Hamiltonian paths, each of which excludes exactly one of the three key edges ${e_{j,1}, e_{j,2}, e_{j,3}}$.
If all three Hamiltonian paths contain $e$, then the pre-assignment gives no information.
If exactly two of the three paths contain $e$, then the path must include the key edge associated with the excluded path, meaning that the corresponding literal is set to false.
If exactly one of the three paths contains $e$, then the excluded key edge must not appear in the unique Hamiltonian cycle, meaning that the corresponding literal is set to true.
The case where none of the valid Hamiltonian paths contains $e$ cannot happen, since that would contradict the assumption that there is a unique Hamiltonian cycle.
Lastly, if the pre-assigned edge $e$ lies in a required-edge gadget (outside the diamond-shaped subgraph) or in an exclusive-OR gadget, the analysis proceeds similarly.
By definition, a pre-assignment to an edge in the exclusive-OR gadget is equivalent to a pre-assignment to one of the two corresponding edges in the associated variable gadget, and if such a corresponding edge is already pre-assigned, then the new pre-assignment provides no additional information.

The Exclude model follows analogously by considering
the local paths that do not contain each pre-assigned edge.
The Mixed model follows by applying the corresponding
argument to each included or excluded edge.
Therefore, if a pre-assignment of $k'$ edges yields a unique Hamiltonian cycle on $G$, this is equivalent to having at most $k$ pre-assigned variables.
Since this pre-assignment leads to a unique Hamiltonian cycle and each gadget is constructed to preserve logical consistency, the assignment guarantees that $\phi(x)$ has a unique satisfying assignment.
\end{proof}
}

\begin{figure}[htb]
\begin{center}
 \includegraphics[width=80mm]{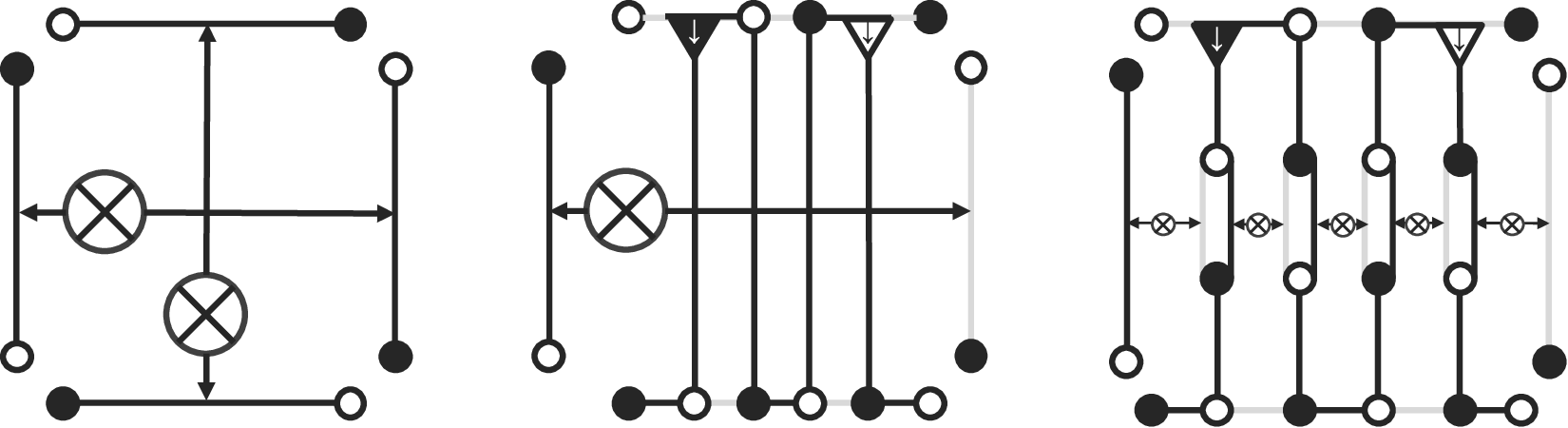}
 \caption{Simulation of an edge crossing between exclusive-OR gadgets using additional exclusive-OR gadgets. 
 Left: a crossing between two exclusive-OR gadgets. 
 Center: one possible Hamiltonian path through the crossing. 
 Right: each crossing between exclusive-OR gadget and an edge is replaced by one exclusive-OR gadget and auxiliary vertices and edges, following the construction in~\cite{GareyandJohnson76}.}
 \label{fig:crossover}
\end{center}
\end{figure}

Note that the reduced graph $G$ is bipartite. We also observe that edge crossings occur only between exclusive-OR gadgets.
To eliminate these crossings and make the graph planar, we apply the crossover gadget, following the same idea as in \cite{GareyandJohnson76}.
As shown in Fig.~\ref{fig:crossover}, one of the two crossing exclusive-OR gadgets is expanded, while the other is replaced by a chain of five exclusive-OR gadgets.

Each crossover introduces eight additional required-edge gadgets, requiring 32 additional pre-assignments in the Include model and 16 in the Exclude and Mixed models.
After accounting for the pre-assignments required by all required-edge gadgets, any remaining pre-assignment in an exclusive-OR or crossover gadget is equivalent to a pre-assignment in a corresponding variable gadget or is redundant. 
After fixing the internal traversals of the required-edge gadgets, each pair of terminal choices of the original gadgets corresponds to exactly one traversal of the crossover gadget.

\FloatBarrier
\begin{lemma}
    Let $G$ be constructed by the reduction, and let $G'$ be obtained by replacing two crossing exclusive-OR gadgets with the crossover gadget in Fig.~\ref{fig:crossover}. Then $(G,k)$ is a yes-instance of PAU-HC if and only if $(G',k+\delta)$ is, where $\delta=32$ for the Include model and $\delta=16$ for the Exclude and Mixed models.
\end{lemma}

Therefore, the reduction preserves correctness even after planarization, and we obtain the following theorem.

\begin{theorem}
    \PAUHC~is for all models $\Sigma_2^P$-complete even if the input graph is cubic planar bipartite.
\end{theorem}

This hardness result yields another hardness proof on split graphs. A \emph{split graph} is a graph whose vertex set can be partitioned into a clique and an independent set; thus, it does not have any induced cycle of length at least 4, which implies that it is a part of a well-studied graph class, \emph{chordal graphs}. 

Let us consider a bipartite graph $G = (A \cup B, E)$ obtained by our reduction. 
By adding all possible edges within $A$ to form a clique, we obtain a split graph. 
Since $G$ is cubic and bipartite, $|A|=|B|$, and thus every Hamiltonian cycle in the resulting split graph must alternate between $A$ and $B$.
This observation implies that any Hamiltonian cycle does not use the edges on the clique side, and thus, it does not affect the uniqueness of the solution in the reduction. Therefore, \PAUHC{} remains $\Sigma_2^P$-hard even when restricted to split graphs.  
\begin{corollary}
\PAUHC{} is $\Sigma_2^P$-complete even when restricted to split graphs.
\end{corollary}

\section{An FPT Algorithm for \PAUHC}
We give fixed-parameter algorithms for the Include, Exclude, and Mixed
models of PAU-HC, parameterized by the treewidth of the input graph.
Our algorithms build on the classical dynamic programming framework
for Hamiltonian Cycle over a nice tree decomposition~\cite{zbMATH00566078}.
For each bag, this framework classifies partial solutions according to
how their path components intersect the bag.

The main difficulty is that minimizing pre-assignment costs separately for structural states loses information needed to determine uniqueness.
Although similar multiplicity tracking was used for PAU-VC \cite{an26}, PAU-HC must additionally handle degrees and path connectivity across structural states, especially when different child-state pairs yield the same state at a join node.
To preserve this information, a \emph{survival profile} records, under a common pre-assignment, the number of compatible partial solutions for each structural state, truncated to $0$, $1$, or $2$, where $2$ denotes at least two.
For example, two pre-assignments $A$ and $B$ of cost one may yield counts $(1,0)$ and $(0,1)$ on structural states $s_1$ and $s_2$, respectively.
Minimizing the cost for each structural state separately would record cost one for both, losing the information that these counts arise from different pre-assignments.
This distinction matters when both states contribute to the same parent state.

The number of structural states for a bag is
\(2^{O(\tw\log\tw)}\), and hence the number of survival profiles is
at most $3^{2^{O(\tw\log\tw)}} = 2^{2^{O(\tw\log\tw)}}$.
We show that these profiles can be updated at every node of a nice tree
decomposition, yielding a
\(2^{2^{O(\tw\log\tw)}}\cdot n\)-time algorithm for all three models.

\subsection{Structural States and Transitions}
We first describe the structural states that form the domain of the
survival profiles. Let $(T,\mathcal B)$ be a nice tree decomposition
of $G=(V,E)$ with an empty root and edge-introduce nodes, where every
edge is introduced exactly once. For a node $t$, let $B_t$ denote its
bag, let $V_t$ be the set of vertices appearing in the subtree rooted
at $t$, and let $E_t$ be the set of edges introduced in that subtree.
We write $G_t=(V_t,E_t)$. Notice that $G_t$ is not necessarily the
subgraph of $G$ induced by $V_t$.

A partial solution at $t$ is an edge set $P\subseteq E_t$ such that
every vertex in $V_t\setminus B_t$ has degree two in $(V_t,P)$ and
every vertex in $B_t$ has degree at most two. Moreover, $(V_t,P)$ must
contain no cycle unless $P$ itself is a Hamiltonian cycle of $G$.
Consequently, unless $P$ is already a Hamiltonian cycle, every
connected component of $(V_t,P)$ is a path meeting $B_t$.

A structural state records how these path components intersect
$B_t$. It is written as a disjoint union of sequences over
$B_t\cup\{\mathord{-}\}$, where $\mathord{-}$ represents a path
segment containing at least one forgotten vertex. Thus, $uv$ means
that the edge $uv$ is used, whereas $u\mathord{-}v$ means that $u$
and $v$ are connected by a path whose internal vertices have been
forgotten. Components are separated by commas; for example,
$abc\mathord{-}d,e$ represents two path components, one containing
$a,b,c,d$ in this order and one consisting of the isolated vertex
$e$. Paths are identified with their reversals, the order of
components is ignored, and consecutive occurrences of
$\mathord{-}$ are compressed.
Every vertex of $B_t$ occurs exactly once in the state.

A completed Hamiltonian cycle is represented by a cyclic structural
state $\langle x_1\cdots x_q\rangle^\circ,$
where cyclic rotations and reversals are identified and the same
convention for $\mathord{-}$ is used. A cyclic state is retained only
when the represented partial solution is a single cycle containing
all vertices of $G$. After all vertices have been forgotten, the
unique accepting state at the root is
$\langle\mathord{-}\rangle^\circ$. Thus, every transition that creates
a vertex of degree greater than two or a cycle that is not a
Hamiltonian cycle of $G$ is discarded.

We generate the valid structural states and their transitions
bottom-up. A leaf has only the empty state, and a
vertex-introduce node adds the introduced vertex as a singleton
component. At an edge-introduce node introducing \(e=uv\),
we distinguish transitions in which \(e\) is unused from those
in which it is used. In the latter case, \(u\) and \(v\) must
have degree at most one; adding \(e\) either merges two path
components or closes a cycle, which is accepted only when it is
a Hamiltonian cycle of \(G\). At a forget node, the forgotten
vertex must have degree two and is replaced in its sequence by
\(\mathord{-}\).

For each node $x$, let $\mathcal S_x$ denote the set of valid
structural states generated at $x$. 
At a join node $t$ with children $t_1,t_2$, two child states
are compatible if their encoded bag degrees and path
connectivities combine into a valid state $s\in\mathcal S_t$.
Let $J_t(s)$ denote the set of compatible pairs producing~$s$.
Since every edge is introduced exactly once,
\(E_{t_1}\cap E_{t_2}=\varnothing\), and every parent partial
solution \(P\) decomposes uniquely as $P=(P\cap E_{t_1})\cup(P\cap E_{t_2}).$ 
This bijection allows us to count parent partial solutions by
summing products of child counts over \(J_t(s)\). For a bag
of size at most \(\tw+1\),
$|\mathcal S_t|=2^{O(\tw\log\tw)}.$

\subsection{Dynamic Programming over Survival Profiles}
To select a minimum pre-assignment leaving exactly one Hamiltonian cycle, we use survival profiles, which are analogous to the characteristics used for PAU-VC \cite{an26} and MU-VC \cite{fioravantes2026}.
In our setting, however, combining profiles requires accounting for the degrees and path connectivity encoded in the structural states defined above.
Fix one of the Include, Exclude, and Mixed models.
For a node $t$, a local
pre-assignment is a pair $A=(F_{\mathrm{in}},F_{\mathrm{ex}})$
of disjoint subsets of $E_t$. An edge in $F_{\mathrm{in}}$ is required
to be used, an edge in $F_{\mathrm{ex}}$ is required not to be used,
and every other edge in $E_t$ is unspecified. Its cost is $\cost(A)=|F_{\mathrm{in}}|+|F_{\mathrm{ex}}|.$
In the Include model, we require $F_{\mathrm{ex}}=\emptyset$; in the
Exclude model, we require $F_{\mathrm{in}}=\emptyset$; and in the
Mixed model, both sets may be nonempty.
Let \(\mathcal A_t\) denote the set of local pre-assignments on \(E_t\) allowed in the fixed model.

For a structural state $s\in\mathcal S_t$, let $\mathcal P_t(s)$ denote
the set of partial solutions at $t$ that realize $s$. A partial solution
$P\in\mathcal P_t(s)$ is compatible with $A$ if $F_{\mathrm{in}}\subseteq P$ and $F_{\mathrm{ex}}\cap P=\emptyset.$
We use the truncation operator $\trunc(x)=\min\{2,x\}.$ 
The \emph{survival profile} induced by $A$ at $t$ is the function $\mu_A^t:\mathcal S_t\longrightarrow\{0,1,2\}$ 
defined by
$\mu_A^t(s)
  =
  \trunc\left(
    \left|
      \left\{
        P\in\mathcal P_t(s):
        F_{\mathrm{in}}\subseteq P
        \text{ and }
        F_{\mathrm{ex}}\cap P=\emptyset
      \right\}
    \right|
  \right).$ 
Thus, $\mu_A^t(s)=2$ means that at least two partial solutions realizing
$s$ remain compatible with the same pre-assignment $A$.
For each survival profile $\mu$, we define
$D_t[\mu]
  =
  \min_{
    A=(F_{\mathrm{in}},F_{\mathrm{ex}})\in\mathcal A_t, 
    \mu_A^t=\mu
  }
  \bigl(|F_{\mathrm{in}}|+|F_{\mathrm{ex}}|\bigr).$ 
We set $D_t[\mu]=\infty$ if no such local pre-assignment exists.

Notice that
the minimization is taken only among pre-assignments inducing the same
complete profile. In particular, counts belonging to different
pre-assignments are never combined coordinatewise.

\paragraph*{Leaf nodes.}
At a leaf $t$, the only structural state is the empty state
$\emptyset$, and the empty partial solution realizes it exactly once.
Hence, for the profile $\mu_0$ given by $\mu_0(\emptyset)=1,$ 
we set $D_t[\mu_0]=0$. All other entries are set to infinity.

\paragraph*{Vertex-introduce and forget nodes.}
Let $t$ be a vertex-introduce or forget node with child $t'$. Write
$s'\to_t s$ if the retained structural transition maps
$s'\in\mathcal S_{t'}$ to $s\in\mathcal S_t$. For a child profile
$\mu$, define the parent profile $\Phi_t(\mu)$ by
$\Phi_t(\mu)(s)
  =
  \trunc\left(
    \sum_{s'\in\mathcal S_{t'}, s'\to_t s}
      \mu(s')
  \right)$   for every $s\in\mathcal S_t.$ 
  No edge is assigned at either type of node. We therefore update $D_t[\Phi_t(\mu)]
  =
  \min\left\{
    D_t[\Phi_t(\mu)],
    D_{t'}[\mu]
  \right\}$ 
for every child profile $\mu$ with finite table value.

\paragraph*{Edge-introduce nodes.}
Let $t$ introduce an edge $e$ and have child $t'$. For
$b\in\{0,1\}$, let $\mathcal R_t^b
  \subseteq
  \mathcal S_{t'}\times\mathcal S_t$
be the retained structural transitions in which $e$ is unused when
$b=0$ and used when $b=1$.

According as $e$ belongs to neither set, $F_{\rm in}$, or
$F_{\rm ex}$, we assign it status $\mathsf{free}$, $\mathsf{in}$, or $\mathsf{ex}$,
respectively.
The corresponding permitted values of $b$ are $L(\mathsf{free})=\{0,1\},
  L(\mathsf{in})=\{1\},
  L(\mathsf{ex})=\{0\}.$
For a child profile $\mu$ and a status $q$, define
$\Phi_t^q(\mu)(s)
  =
  \trunc\left(
    \sum_{b\in L(q)}
    \sum_{s'\in\mathcal S_{t'}, 
                    (s',s)\in\mathcal R_t^b}
      \mu(s')
  \right)$ for every $s\in\mathcal S_t.$
The admissible status sets are $Q_{\mathrm{Include}}=\{\mathsf{free},\mathsf{in}\}$,
  $Q_{\mathrm{Exclude}}=\{\mathsf{free},\mathsf{ex}\},$
and $Q_{\mathrm{Mixed}}=\{\mathsf{free},\mathsf{in},\mathsf{ex}\}.$
Let $c(\mathsf{free})=0, c(\mathsf{in})=c(\mathsf{ex})=1.$
For every child profile $\mu$ with finite table value and every
admissible status $q$, we update $D_t[\Phi_t^q(\mu)]
  =
  \min\left\{
    D_t[\Phi_t^q(\mu)],
    D_{t'}[\mu]+c(q)
  \right\}.$

\paragraph*{Join nodes.}
Let $t$ be a join node with children $t_1$ and $t_2$. 
For child profiles $\mu_1$ and $\mu_2$, define
$(\mu_1\Join_t\mu_2)(s)
  =
  \trunc\left(
    \sum_{(s_1,s_2)\in J_t(s)}
      \mu_1(s_1)\mu_2(s_2)
  \right).$ 
Since $E_{t_1}$ and $E_{t_2}$ are disjoint, child pre-assignments
combine admissibly and their costs add. Hence, for every pair with
finite table values, we update
$D_t[\mu_1\Join_t\mu_2]
  =
  \min\left\{
    D_t[\mu_1\Join_t\mu_2],
    D_{t_1}[\mu_1]+D_{t_2}[\mu_2]
  \right\}.$ 

\paragraph*{Root condition.}
Let $r$ be the empty root and let $\rho=\langle\mathord{-}\rangle^\circ$
be its accepting structural state. 
Partial solutions realizing $\rho$ are precisely the Hamiltonian cycles of $G$. 
Consequently, $\mu(\rho)=1$ holds exactly when the pre-assignment inducing $\mu$ is
compatible with exactly one Hamiltonian cycle. The optimum value is therefore
$\min\left\{
    D_r[\mu] : \mu(\rho)=1
  \right\},$ 
where the minimum of the empty set is defined as $+\infty$.
Thus, $(G,k)$ is a yes-instance if and only if this value is at
most~$k$.

\subsection{Correctness and Running Time}

We use the elementary identities
$\trunc(x+y)=\trunc(\trunc(x)+\trunc(y))$ and $\trunc(xy)=\trunc(\trunc(x)\trunc(y))$
for nonnegative integers $x,y$.

\begin{lemma}
For every node \(t\) and profile
\(\mu:\mathcal S_t\to\{0,1,2\}\), \(D_t[\mu]\) is the minimum
cost of a local pre-assignment \(A\in\mathcal A_t\) satisfying
\(\mu_A^t=\mu\).
\end{lemma}

\begin{proof}
We proceed by induction over the tree decomposition. The claim
is immediate at a leaf. At a vertex-introduce or forget node,
the local pre-assignment is unchanged, and every parent partial
solution arises uniquely from a child partial solution through
a valid structural transition. Hence its profile is exactly
\(\Phi_t(\mu)\).

At an edge-introduce node, every local pre-assignment
decomposes uniquely into its restriction to the child edge set
and the status \(q\) of the introduced edge. Compatible parent
partial solutions correspond precisely to child partial
solutions through the transitions permitted by \(q\), giving
the profile \(\Phi_t^q(\mu)\) and the additional cost \(c(q)\).

Finally, at a join node, both the pre-assignment and every
parent partial solution decompose uniquely over the disjoint
edge sets \(E_{t_1}\) and \(E_{t_2}\). Therefore, the number of
parent partial solutions is the sum, over \(J_t(s)\), of the
products of the corresponding child counts. The identities
above show that their truncated counts suffice. In every case,
the update considers all possible decompositions and retains
the minimum cost for each complete profile.
\end{proof}

At the empty root \(r\), partial solutions realizing
\(\rho=\langle\mathord{-}\rangle^\circ\) are precisely the
Hamiltonian cycles of \(G\). The root condition therefore
returns the minimum cost of a pre-assignment compatible with
exactly one Hamiltonian cycle.

Let $N=\max_t|\mathcal S_t|=2^{O(\tw\log\tw)}.$ 
There are at most \(3^N\) survival profiles at each node. A
unary node can be processed in \(3^N N^{O(1)}\) time, while
a join node examines at most \(9^N\) pairs of profiles and
takes \(9^N N^{O(1)}=2^{O(N)}\) time. Since a nice tree
decomposition with edge-introduce nodes has
\(\tw^{O(1)}n\) nodes, the total running time is
$2^{O(N)}\cdot n
  =
  2^{2^{O(\tw\log \tw)}}\cdot n.$

We obtain the following theorem.
\begin{theorem}
Given an $n$-vertex graph \(G\) with a tree decomposition of
width $\tw$, the Include, Exclude, and Mixed models of PAU-HC can each
be solved in $2^{2^{O(\tw\log \tw)}}\cdot n$ time.
\end{theorem}

This algorithm is primarily intended for theoretical studies of PAU-HC on bounded-treewidth graphs, where it runs in linear time for every fixed treewidth.

\section{Conclusion}

We introduced \PAUHC\ as a quantitative framework for
measuring how close a graph is to having a unique Hamiltonian
cycle. We proved that the Include, Exclude, and Mixed models
are $\Sigma_2^P$-complete even on cubic planar bipartite
graphs and split graphs, and hence on chordal graphs. In
contrast, all three models are fixed-parameter tractable
parameterized by treewidth. The main algorithmic difficulty
is that pre-assignments cannot be optimized independently
for individual structural states. Our survival profiles retain
the correlations among partial solutions compatible with the
same pre-assignment and yield a
$2^{2^{O(\tw\log\tw)}}\cdot n$-time algorithm.

The main open question concerns whether the
double-exponential dependence on treewidth is unavoidable.
The tight bounds known for two-block QBF, projected model
counting, and Choosability make such a dependence plausible,
but they do not imply a lower bound for \PAUHC.
A natural route to an ETH-based lower bound ruling out
$2^{2^{o(\tw)}}\cdot n^{O(1)}$ time would be a
treewidth-preserving reduction from a problem with such a
lower bound, or a reduction that compresses an ETH-hard
instance into a \PAUHC\ instance of logarithmic treewidth.
 Whether the present hardness construction can be
adapted for this purpose remains open. Independently, it is
natural to ask whether the extra $\log\tw$ in the inner exponent can be removed,  yielding a
$2^{2^{O(\tw)}}\cdot n^{O(1)}$-time algorithm. 
Within our survival-profile framework, such an improvement
would call for compressing the structural states or their
survival correlations without losing the information needed
for uniquification. 

Further questions concern restricted classes such as grid
and line graphs, and extensions to Hamiltonian paths and
other combinatorial search problems.

\section*{Acknowledgments}
This work was in part supported by KAKENHI JP22H00513, JP23K10981, JP24K02898, JP25K03077, and JP26K23808, and 
CRONOS Grant Number JPMJCS24K2. 

\section*{Generative AI Disclosure}
During the preparation of this work, the authors used GPT-5.6 Sol, GPT-6,
and GPT-6 Pro to assist with drafting
and revising the manuscript, translating text into English,
checking mathematical proofs, and identifying and correcting errors.
The authors are fully responsible for the content.

\bibliography{arxiv}

\end{document}